# Deep learning-based spot-map generation for automated proton planning in prostate stereotactic body radiotherapy

*Xueyan Tang, PhD, Hok Wan Chan Tseung, PhD, Mark Pepin, PhD, Lin Ma, PhD, Satomi Shiraishi, PhD, Brandon Reber, PhD, Jiasen Ma, PhD, David M. Routman, MD, Jed E. Johnson, PhD, Jing Qian, PhD*

Department of Radiation Oncology, Mayo Clinic, Rochester, MN

## Abstract

**Background:** Proton treatment planning often requires repeated manual objective adjustment and optimization. Deep-learning-based generation of proton spot maps offers a route to reducing planning effort while maintaining dosimetric quality.

**Purpose:** To develop and evaluate two complementary deep-learning-based workflows for automated proton planning in prostate stereotactic body radiotherapy.

**Methods:** A cohort of 259 patients was divided into 207 training, 26 validation, and 26 test patients. GenSpot-Direct used a transformer-based network to generate spot-map representations from CT, prescription, and predefined four-field geometry without intermediate dose prediction. GenSpot-Dose combined dose prediction with dose-conditioned spot-map generation. Both workflows applied sparse reconstruction and single-pass prescription-guided refinement using the generated plan’s own Monte Carlo (MC)-calculated dose, without patient-specific clinical dose inputs, manual objective tuning or spot editing. Evaluation included computational efficiency, composite dosimetry, 13 dose-volume criteria, spot-map characteristics, and robustness across 21 combinations of 3-mm setup shifts and ±3% range uncertainty. A five-patient Eclipse substudy assessed import, compatibility checks, visual dose-volume histogram agreement, and estimated beam-on time.

**Results:** Mean planning times through final spot-map generation, excluding the final MC dose calculation, were 1.73 ± 0.06 min for GenSpot-Direct and 6.11 ± 0.52 min for GenSpot-Dose. Clinical target volume (CTV) mean absolute errors in physical dose were 0.452 ± 0.073 and 0.449 ± 0.087 Gy, respectively, with CTV-restricted 3%/3 mm gamma passing rates of 98.15 ± 1.47% and 97.81 ± 1.71%. Cohort-mean differences in CTV $D_{95\%}$ and $D_{5\%}$ from clinical references were within 0.06 Gy. Both workflows met nominal target criteria in all 26 patients. All 13 criteria were satisfied in 25/26 GenSpot-Direct plans (96.2%), 24/26 GenSpot-Dose plans (92.3%), and 25/26 clinical references (96.2%). Cohort-mean worst-case CTV $D_{95\%}$ exceeded 95% of prescription for both workflows. All 10 generated plans in the Eclipse substudy were successfully imported and passed plan check scripts. Mean estimated beam-on times were 3.64, 3.55, and 3.48 min for GenSpot-Direct, GenSpot-Dose, and clinical plans, respectively.

**Conclusions:** Deep-learning-based generation with single-pass prescription-guided refinement produced proton plans automatically within minutes, with target dosimetry close to clinical references and successful Eclipse integration. GenSpot-Direct enabled direct anatomy-to-plan generation, while GenSpot-Dose provided a complementary dose-guided pathway. Together, these workflows support rapid automated proton planning and provide a foundation for future personalization.

# 1. Introduction

Pencil beam scanning (PBS) proton therapy offers precise control of dose through the positions, energies, and weights of individual proton spots.[1] Developing a plan that balances target coverage, normal-tissue sparing, and robustness to setup and range uncertainties often requires repeated objective adjustment, inverse optimization, and dose calculation.[2-4] This process can be time-consuming, motivating approaches that reduce planning effort while maintaining dosimetric quality. Efficient plan generation is particularly important for adaptive proton therapy, where replanning and evaluation must fit within a limited treatment interval.[5,6]

Artificial intelligence (AI) has been applied to accelerate anatomical segmentation, dose calculation, and linear energy transfer estimation, reducing the effort required to prepare and evaluate proton plans.[7-11] However, faster execution of these individual tasks does not eliminate the planning decisions and optimization cycles needed to determine treatment parameters. Recent AI approaches have therefore increasingly targeted planning itself. Knowledge-based methods derive objectives from prior plans, and deep-learning dose predictions guide dose-mimicking optimization.[12-14] Reinforcement-learning agents automate objective adjustment, while emerging large language model approaches interpret planning goals and coordinate optimization within treatment-planning systems.[15-18] These methods generally use AI to guide an inverse-planning process that determines the final treatment parameters. A complementary approach is to use deep learning to generate patient-specific proton spot maps (PSMs) from anatomy and prescription information. The aim is to produce plans whose calculated dose distributions are already close to the desired solution, so that only limited adjustments through rapid, automated prescription-guided refinement are needed to meet the planning objectives.

The previously reported GenSpot framework converted CT and a supplied dose distribution into a PSM.[19] Its physics-informed projected proton spot map (PrPSM) representation connected anatomical voxel grids with energy-dependent spot information, enabling sparse reconstruction of spot positions, energies, and weights.[7] However, that study used clinical Monte Carlo (MC) doses from completed plans as inputs, so the supplied distributions were already known to be achievable. It therefore established reconstruction of an existing dose solution rather than generation of a new treatment plan. Its application to planning remained limited by the requirement for a suitable dose input.

Here, we developed two complementary workflows for automated proton plan generation in prostate stereotactic body radiotherapy (SBRT). GenSpot-Direct generates spot maps from CT, prescription-encoded targets, and beam information without intermediate dose prediction, providing a streamlined anatomy-to-plan pathway. GenSpot-Dose first predicts a patient-specific dose distribution and uses it to guide spot-map generation, retaining an explicit dosimetric intermediate. Both incorporate a single prescription-guided refinement pass based on the generated plan’s own dose. Given contoured CT, prescription, and predefined beam geometry, the workflows generate and refine plans without a patient-specific clinical dose, manual objective tuning, or spot editing. The present study thus advances beyond dose-to-spots reconstruction to automated generation of new plans.

We evaluated computational efficiency, final composite-dose agreement with clinical references, target and organ-at-risk dose-volume endpoints, planning-criterion fulfillment, and spot-map characteristics in a single-institution prostate SBRT cohort. Robustness was assessed across 21 combinations of setup and range settings. A five-patient Eclipse substudy examined plan import, script-based compatibility checks, visual dose-volume histogram agreement, and estimated beam-on time. These evaluations tested whether the proposed workflows could combine rapid automated generation with competitive dosimetric performance and practical integration into the clinical treatment-planning environment.

## 2. Materials and methods

### 2.1 Study cohort

The cohort comprised 259 patients with clinically delivered prostate SBRT plans generated for a Hitachi ProBeat-V proton therapy system. Each plan used two lateral and two anterior-oblique fields optimized using single-field optimization. Of the 259 plans, 203 prescribed either 38 or 40 Gy in five fractions to a single target level. The remaining 56 used a simultaneous integrated boost (SIB), most commonly prescribing 38 Gy to the primary target and 40 Gy to the boost target. Clinical plans were robustly optimized for independent setup shifts of ±3 mm along the left-right, anterior-posterior, and superior-inferior axes and range uncertainties of ±3%. The institutional robustness criterion required worst-case clinical target volume (CTV) $D_{95\%}$ to be at least 95% of the corresponding prescription dose.

The patient-level partition from the original GenSpot study was retained: 207 patients for training, 26 for validation, and 26 for testing. Identical assignments were used across the AI models, with all four fields from each patient assigned to the same subset. Each test patient contributed a clinical reference plan and one generated plan from each workflow, yielding 52 generated plans.

Available data included noncontrast planning CT, anatomical contours, prescriptions, beam geometry, clinical spot maps, and dose distributions. CT images were acquired using Siemens SOMATOM Definition AS 20 scanners at 120 kVp with 1-mm slice thickness. Contours included the external body, CTVs, bladder, rectum, femoral heads, and large bowel. Clinical PSMs specified each spot’s transverse position at the isoplane, nominal energy, and proton number. The institutional review board approved the study on September 5, 2023 (IRB 23-007140). Data were anonymized, and written informed consent was obtained.

### 2.2 Automated workflow and input preparation

Both workflows automated image preparation, neural-network inference, spot-map reconstruction, single-pass prescription-guided refinement, and final MC calculation. Inputs were contoured CT, prescription, and predefined beam geometry; no patient-specific manual objective tuning or spot editing was performed. For test patients, the clinical MC dose was used only for evaluation and was not supplied during plan generation or refinement.

CT images, contours, and dose distributions were converted from Digital Imaging and Communications in Medicine (DICOM) to Neuroimaging Informatics Technology Initiative (NIfTI) while preserving spatial correspondence.[20] Volumes were centered on the treatment isocenter, resampled to 2.5-mm isotropic spacing, and cropped or padded to $256 \times 256 \times 256$ voxels. CT values were clipped to [−1000, 1000] Hounsfield units and divided by 1000. Contours were converted to binary masks.

Field-dose prediction was performed in patient coordinates. PrPSM prediction and PSM reconstruction used beam’s-eye-view (BEV) coordinates obtained by rotating volumes about the isocenter according to the gantry and couch angles. In BEV coordinates, the beam axis defined depth, and the transverse axes matched the spot-map coordinates at the isoplane. A prescription map encoded each target voxel’s prescribed dose relative to 40 Gy, with zero outside the targets and the higher prescription retained where targets overlapped.

## 2.3 Learned spot-map generation

GenSpot-Direct and GenSpot-Dose denote the complete automated planning workflows, comprising learned spot-map generation, sparse reconstruction, and single-pass prescription-guided refinement (Figure 1). The workflows differ in how the initial PrPSMs are predicted. GenSpot-Direct uses anatomy, prescription, and beam information, whereas GenSpot-Dose first predicts field-dose distributions and uses them with CT to guide PrPSM prediction. Both pathways reconstruct explicit PSMs, which then undergo the shared refinement described in Section 2.4. All plan-level evaluations use the final refined plans.

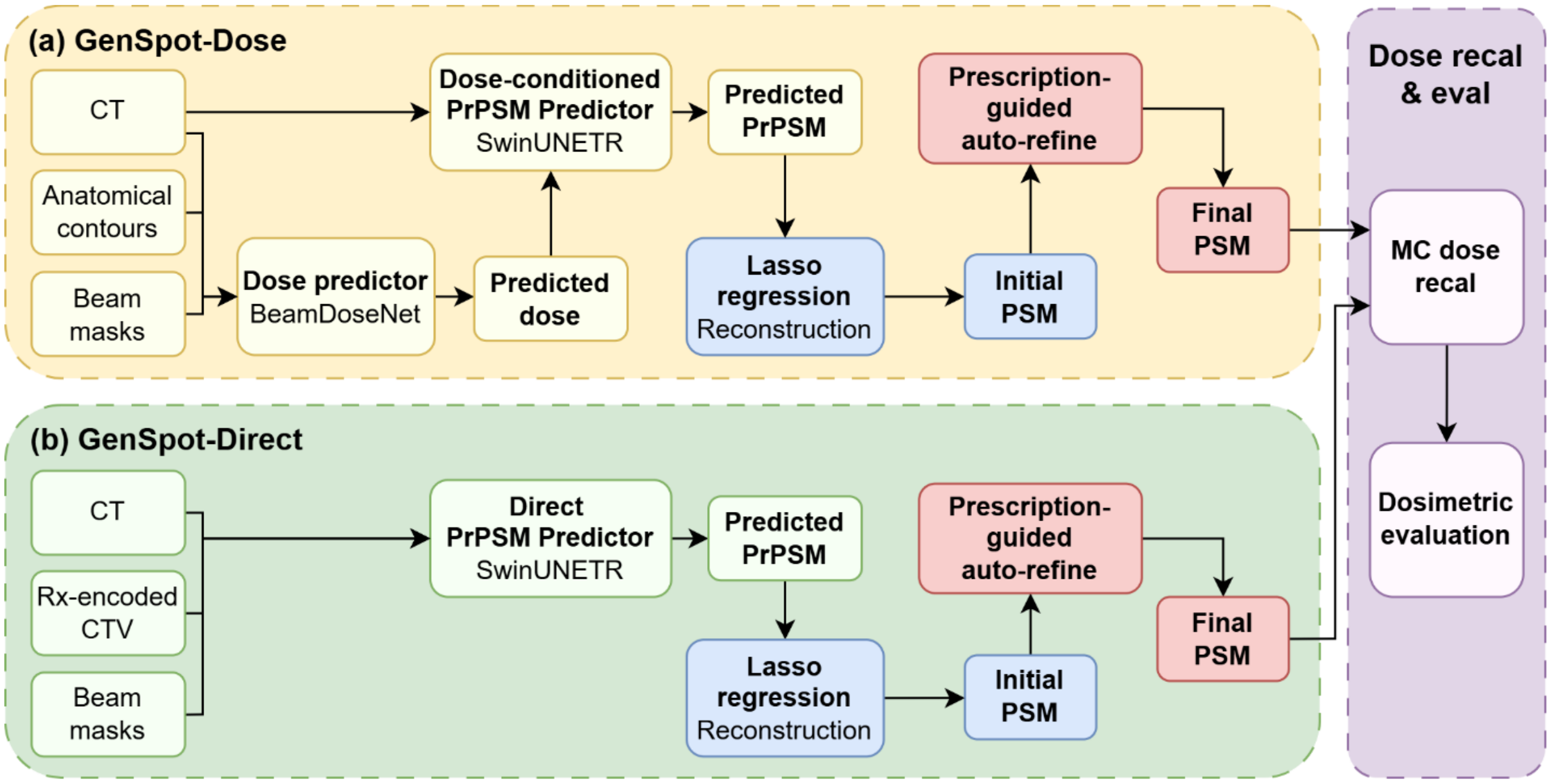

Figure 1. Overview of the (a) GenSpot-Dose and (b) GenSpot-Direct workflows for PSM generation and dosimetric evaluation.

### 2.3.1 Projected proton spot map

Reference PrPSMs were constructed from clinical PSMs using the original GenSpot projection method.[7] Each spot was assigned to a transverse voxel in the BEV grid and projected along the beam-depth direction. A voxel size of 2.5 mm was used to match the other preprocessed BEV images. This grid spacing was finer than the approximately 4-mm mean spot spacing in the clinical plans and was selected to limit spatial discretization error when mapping transverse spot positions to the voxel grid. The PrPSM was defined as

$$PrPSM(x, y, z) = \sum_{s \in S_{x,y}} n_s \cdot PDD\big(E_s, WET(x, y, z)\big), \tag{1}$$

where $S_{x,y}$ is the set of spots at transverse location $(x, y)$, $n_s$ is the proton number of spot s, $E_s$ is its nominal energy, and $PDD$ is the commissioned percentage depth-dose evaluated at the cumulative water-equivalent thickness (WET). WET was calculated by integrating the CT-derived stopping-power ratio along the beam path. Contributions from spots sharing the same transverse coordinates were summed across energies.

This construction preserves a linear relationship between spot weights and PrPSM values, enabling sparse reconstruction of the PSM. Because lateral scattering is not explicitly modeled, the PrPSM serves as a physics-informed fluence representation rather than a physical dose distribution. Figure 2 illustrates the relationship among the PSM, PrPSM, and dose.

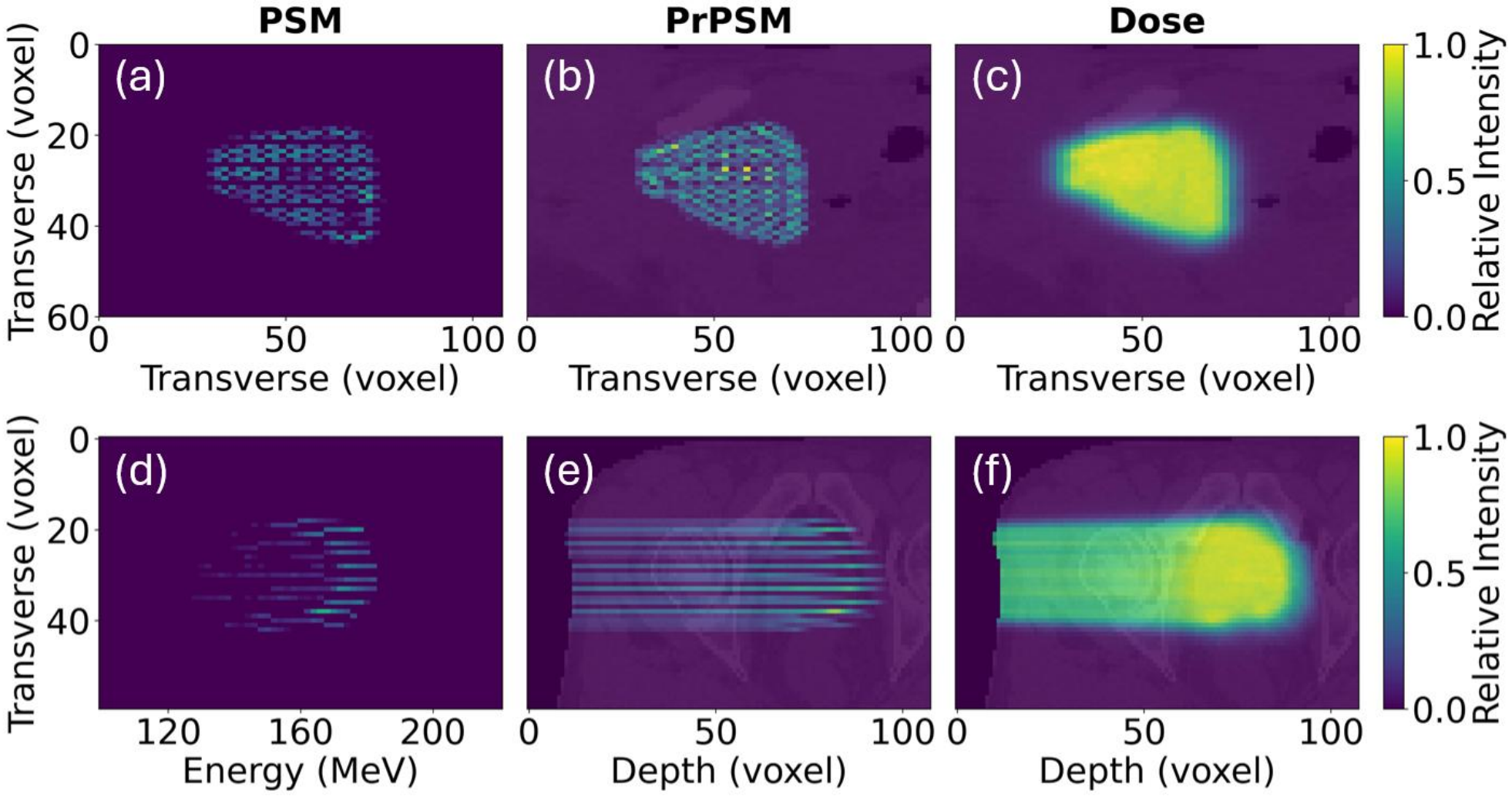

Figure 2. Representative PSM, PrPSM, and dose views in beam-transverse (top row) and beam-depth (bottom row) planes. The third PSM coordinate is nominal energy; the PrPSM and dose use physical beam depth. Relative intensities illustrate the different representations. PSM, proton spot map; PrPSM, projected proton spot map.

### 2.3.2 GenSpot-Direct: anatomy-to-plan generation

GenSpot-Direct used a three-channel, three-dimensional SwinUNETR to predict the PrPSM from CT, Rx mask, and beam-path mask resampled in BEV coordinate system.[21,22] The network comprised a hierarchical transformer encoder and a UNet-style decoder.[23] The beam-path mask was formed by expanding the combined CTV by 2.5 cm, projecting it along the beam direction, and intersecting the resulting corridor with the external body. No clinical or predicted dose distribution was supplied to the network.

Reference PrPSMs were divided by a fixed constant C, defined as the largest voxel value across the training reference PrPSMs. The same constant was applied to validation and test data and restored absolute proton numbers during reconstruction. This scaling removed the need for a field-dose input to determine absolute spot weights.

Training minimized mean absolute error (MAE) within the beam-path mask plus 0.2 times MAE outside it. Optimization used Adam, an initial learning rate of 0.002 with cosine annealing, and a batch size of eight. Training continued for up to 3000 epochs, with early stopping after 300 epochs without validation improvement; the checkpoint with the lowest validation loss was selected. Transverse flips, translations, and rotations about the beam axis were applied jointly to inputs and reference PrPSMs. Depth reversal and rotations about the transverse axes were excluded. Remaining architecture and regularization settings followed the original GenSpot implementation. PrPSM models were implemented in PyTorch and trained using four NVIDIA A100 GPUs with fixed random seeds.[24]

### 2.3.3 GenSpot-Dose: dose-guided generation

GenSpot-Dose first used BeamDoseNet, a beam-conditioned three-dimensional UNet, to predict four field-dose distributions from CT, anatomical masks, and field-specific beam masks.[14] An anatomy encoder extracted shared patient features, while a shared-weight beam encoder processed each field. Anatomical and beam features were combined through feature-wise modulation at higher resolutions and cross-attention at coarser resolutions. A shared field decoder produced nonnegative dose predictions restricted to the external body.

The supervised loss combined field-level and composite-plan L1 terms. Field-dose errors were evaluated within the body where the clinical field dose exceeded 1% of its maximum, with additional weighting inside the CTV. Field loss weights depended on mean CTV dose contributions and were bounded between 0.5 and 3.0. The composite term penalized differences between the summed predicted field doses and the clinical composite dose.

Each predicted field dose was transformed to BEV coordinates and divided by its maximum. The normalized dose and BEV CT formed the two-channel input to the pretrained SwinUNETR PrPSM predictor. Its weights and PrPSM normalization convention were retained from the original GenSpot study without fine-tuning on predicted-dose inputs. The predicted field-dose maximum was retained to restore absolute spot weights during reconstruction.

### 2.3.4 Sparse reconstruction of spot parameters

Predicted PrPSMs were converted to initial PSMs by column-wise nonnegative Lasso regression.[25,26] A column was inactive when its maximum normalized intensity was ≤0.001. For each active column, commissioned PDD curves sampled along its CT-derived WET profile formed the regression matrix. Candidate energies were restricted to the commissioned, nonuniform energy grid. The regularization parameter was selected independently for each column from 60 logarithmically spaced values between $10^{-8}$ and $10^{-3}$ using five-fold cross-validation over contiguous depth intervals.

Fitted coefficients were converted to proton numbers using the predicted field-dose maximum and original PrPSM scaling for GenSpot-Dose, or the training-derived constant C for GenSpot-Direct. The commissioned proton-to-MU calibration was then applied, and spots below 0.001 monitor units (MU) were removed. The modeled contributions of retained spots were subtracted from the predicted column, and the residual was refitted until its maximum was $<0.001$ or no additional spots survived filtering. Retained spots were accumulated to form the initial four-field plan, specifying transverse positions, nominal energies, and proton numbers.

## 2.4 Single-pass prescription-guided refinement

Both workflows applied the same automated refinement to the reconstructed spot maps. MC calculations provided baseline dose distributions. Refinement adjusted spot weights using the prescription and the generated plan’s own dose; the clinical reference dose was reserved for evaluation.

An approximate dose-influence matrix was constructed using a computationally efficient analytical dose model.[27] Hot and cold regions within the CTV were identified from positive and negative differences, respectively, between the MC-calculated dose and the corresponding prescription. Spot weights were refined jointly across all four fields in a single pass, with gradients calculated using these dose differences and the approximate dose-influence matrix.

The updated spot maps were recalculated with MC to obtain the final composite dose, with no further spot-weight adjustment. Matrix construction and spot-weight refinement were included in the refinement time reported in Section 3.1.

## 2.5 Monte Carlo dose recalculation

Doses from clinical and generated PSMs were recalculated using the same institutionally commissioned, GPU-accelerated MC proton transport engine and identical calculation settings.[28] The dose recalculated from the clinical PSMs served as the reference. For each workflow, doses from the four generated field-specific PSMs were calculated separately and combined in patient coordinates to obtain the composite-plan dose. All final doses were evaluated in absolute dose units (Gy) after spot proton numbers were restored.

## 2.6 Plan evaluation

Evaluation assessed computational efficiency, composite dosimetry, robustness, spot-map characteristics, and treatment-planning-system integration. Final generated plans were compared with paired clinical references in the 26-patient test cohort. Eclipse integration was examined in a five-patient subset.

### 2.6.1 Computational efficiency and spot-map characteristics

Computational efficiency was assessed by measuring wall-clock time for initial spot-map generation and planning through final refined PSM generation. The final MC dose calculation was timed separately.

Final spot maps were characterized by active spot count, active energy-layer count, and total proton number per plan. An active spot had positive proton weight, and an active energy layer contained at least one active spot. Counts and proton numbers were summed across the four fields, with energy layers counted separately for each field. Plan-level descriptors were summarized across the 26 test patients.

### 2.6.2 Composite dosimetry and planning criteria

Physical and biological doses were evaluated against the corresponding clinical MC references. For each proton field, the MC transport engine scored physical dose-to-medium and dose-averaged linear energy transfer ($LET_d$) in each voxel. Biological dose was calculated using a LET-dependent relative biological effectiveness (RBE) model as

$$D_{\mathrm{bio},f} = D_{\mathrm{m},f} \times 1.1\left(0.88 + 0.08\,\mathrm{LET}_{d,f}\right) \tag{2}$$

where $D_{\mathrm{m},f}$ is the full-course physical dose-to-medium for field $f$, and $\mathrm{LET}_{d,f}$ is expressed in keV/μm. The resulting field biological doses were resampled to a common 2.5-mm isotropic grid and summed to obtain the composite biological dose in Gy.[29]

Dose agreement was assessed separately for physical and biological doses. Voxelwise MAE was calculated within the CTV and the nonzero-dose region of the body, while three-dimensional global gamma analysis was restricted to the CTV. For each dose quantity, gamma analysis was normalized to the maximum corresponding clinical composite dose within the body, using 3%/3 mm as the primary criterion with a 10% low-dose threshold relative to that maximum. The search increment was one tenth of the distance-to-agreement criterion.

Dose-volume endpoints included CTV $D_{95\%}$ and $D_{5\%}$ and organ-at-risk (OAR) $D_{mean}$ and $D_{5\%}$. $D_{95\%}$ and $D_{5\%}$ denote doses received by 95% and 5% of a structure, respectively. CTV endpoints were evaluated separately for each target using its corresponding prescription. For simultaneous integrated boost (SIB) plans, each endpoint was averaged across the primary and boost CTVs to obtain one value per patient before cohort-level analysis. Signed differences were calculated as generated minus clinical dose within each patient.

Thirteen institutional dose-volume criteria were evaluated. CTV requirements were $D_{95\%} \geq 95\%$ of prescription and $V_{107\%} < 10\%$. Bladder criteria were $V_{107\%} < 0.3$ $cm^3$ and $V_{50\%} \leq 40\%$; rectal criteria were $V_{107\%} < 0.3$ $cm^3$, $V_{50\%} < 50\%$, and $V_{90\%} < 10\%$. Each femoral head was assessed using $V_{20\,Gy} \leq 10$ $cm^3$, $V_{107\%} \leq 0.3$ $cm^3$, and $V_{40\%} \leq 5\%$. Here, V denotes the absolute or relative volume receiving at least the specified dose. Structure-level fulfillment required all criteria for that structure to pass, while overall fulfillment required all 13 criteria.

### 2.6.3 Setup and range robustness

Robustness was evaluated across 21 scenarios formed by crossing seven patient positions with three range settings. Positions comprised the unshifted position and six single-axis shifts of 3 mm: left, right, anterior, posterior, superior, and inferior. The MC transport engine modeled ±3% range uncertainty using CT density factors of 1.03, 1.00, and 0.97 for shorter, nominal, and longer range, respectively. This yielded one nominal, two range-only, six setup-only, and 12 combined setup–range scenarios.

The same perturbation was applied to all four fields within each scenario. Spot maps remained fixed, without reoptimization or renormalization, and field doses were summed before composite-plan evaluation. For each patient, worst-case CTV $D_{95\%}$ was the minimum across all 21 scenarios, while worst-case CTV $D_{5\%}$ and OAR endpoints were the corresponding maxima. Worst cases were determined separately for each endpoint. CTV $D_{95\%}$ was expressed as a percentage of prescription and assessed against the institutional 95% coverage threshold. Other endpoints were reported in physical Gy, with the femoral heads evaluated as a combined structure.

#### 2.6.4 Eclipse integration and estimated beam-on time

The five tests were chosen to span the performance range. Both generated plans from each of five test patients were imported into the corresponding Eclipse patient record. A post-import plan-check script assessed compatibility, including minimum spot MU limit, spots outside the expected field size and individual spot weights exceeding 0.75 MU, etc. Generated and clinical DVHs, recalculated by the Eclipse dose calculation algorithm, were visually reviewed to assess whether their relative target and OAR dose patterns were consistent with the MC comparison.

Beam-on time was estimated for each field using a clinically commissioned Eclipse script.[30,31] The four field estimates were summed for each generated and matched clinical plan, yielding 15 plan-level estimates across five patients. Paired differences were calculated as generated minus clinical beam-on time. These estimates were reported separately from computational planning time and did not represent measured delivery times or total treatment-session durations.

### 2.7 AI-assisted manuscript preparation

During manuscript preparation, the authors used ChatGPT (OpenAI; GPT-6) to improve the clarity and readability of author-written text. The authors reviewed and revised all AI-assisted text, verified its scientific accuracy, and take full responsibility for the final manuscript.

## 3. Results

### 3.1 Computational efficiency and spot-map characteristics

Both workflows generated four-field proton plans for all 26 test patients without patient-specific manual objective tuning or spot editing. Mean planning times from DICOM loading through final refined PSM generation, excluding the final MC dose calculation, were 1.73 ± 0.06 min for GenSpot-Direct and 6.11 ± 0.52 min for GenSpot-Dose (Table 1).

Model loading and inference on one NVIDIA A100 GPU required 6.9 ± 0.2 s for GenSpot-Direct and 12.4 ± 0.3 s for GenSpot-Dose. CPU-based sparse reconstruction required 19.7 ± 1.7 s for each workflow. Preprocessing and mask generation accounted for most of the difference in initial-generation time, requiring 22.3 ± 1.1 s for GenSpot-Direct and 279.8 ± 26.2 s for GenSpot-Dose. Refinement and final MC dose calculation required 55 and 52 s, respectively, for each workflow.

Generated plans contained fewer active spots on average than the clinical references: 17,222 for GenSpot-Direct and 16,257 for GenSpot-Dose, compared with 17,910 for clinical plans. The reduction was statistically significant for GenSpot-Dose ($p = 0.007$) but not GenSpot-Direct ($p = 0.244$). Mean active energy-layer counts were slightly higher for GenSpot-Direct (136.77; $p = 0.036$) and lower for GenSpot-Dose (129.69; $p = 0.020$) than for clinical plans (133.19). Total proton numbers did not differ significantly from the clinical references for either GenSpot-Direct ($p = 0.537$) or GenSpot-Dose ($p = 0.274$; Table 1).

| Endpoint | Clinical | GenSpot-Direct | GenSpot-Dose | p(Direct) | p(Dose) |
| --- | --- | --- | --- | --- | --- |
| Active spots | 17,910 ± 5,003 | 17,222 ± 2,959 | 16,257 ± 3,128 | 0.244 | 0.007 |
| Active energy layers | 133.19 ± 21.23 | 136.77 ± 16.13 | 129.69 ± 18.44 | 0.036 | 0.020 |
| Total protons ($\times 10^{10}$) | 94.77 ± 23.61 | 95.61 ± 22.29 | 96.51 ± 22.11 | 0.537 | 0.274 |
| Initial PSM generation (min) | - | 0.82 ± 0.03 | 5.20 ± 0.44 | - | - |
| Planning time to final PSM (min) | - | 1.73 ± 0.06 | 6.11 ± 0.52 | - | - |
| Estimated beam-on time (min) | 3.48 ± 0.73 | 3.64 ± 0.50 | 3.55 ± 0.57 | 0.226 | 0.434 |

Table 1. Plan characteristics, computational efficiency, and Eclipse integration. Values are reported per plan as mean ± standard deviation. Spot counts, energy-layer counts, proton numbers, and estimated beam-on times are summed across the four fields. p(Direct) and p(Dose) denote p-values from two-sided paired t-tests comparing GenSpot-Direct and GenSpot-Dose, respectively, with the matched clinical plans.

## 3.2 Dose prediction and final composite-dose agreement

Final GenSpot-Direct and GenSpot-Dose plans achieved physical CTV MAEs of 0.452 ± 0.073 and 0.449 ± 0.087 Gy, respectively, with CTV-restricted 3%/3 mm gamma passing rates of 98.15 ± 1.47% and 97.81 ± 1.71% (Table 2). Mean body MAE was 0.113 Gy for both workflows.

The intermediate BeamDoseNet prediction had a lower mean physical CTV MAE of 0.393 ± 0.109 Gy, but a higher body MAE of 0.125 ± 0.040 Gy and a lower CTV gamma passing rate of 97.22 ± 4.43% than either final generated-plan group. Biological-dose CTV MAEs were 0.681 ± 0.099 Gy for GenSpot-Direct and 0.652 ± 0.132 Gy for GenSpot-Dose, with corresponding gamma passing rates of 94.72 ± 3.56% and 95.59 ± 3.06%. Biological-dose prediction metrics were not available for BeamDoseNet. Figure 3 shows representative dose distributions, signed differences, and profiles.

| Dose quantity / endpoint | BeamDoseNet prediction | GenSpot-Direct | GenSpot-Dose |
| --- | --- | --- | --- |
| Physical: CTV MAE (Gy) | 0.393 ± 0.109 | 0.452 ± 0.073 | 0.449 ± 0.087 |
| Physical: Body MAE (Gy) | 0.125 ± 0.040 | 0.113 ± 0.031 | 0.113 ± 0.037 |
| Physical: CTV gamma 3%/3 mm (%) | 97.22 ± 4.43 | 98.15 ± 1.47 | 97.81 ± 1.71 |
| Biological: CTV MAE (Gy) | - | 0.681 ± 0.099 | 0.652 ± 0.132 |

| Dose quantity / endpoint | BeamDoseNet prediction | GenSpot-Direct | GenSpot-Dose |
| --- | --- | --- | --- |
| Biological: Body MAE (Gy) | - | 0.130 ± 0.036 | 0.129 ± 0.042 |
| Biological: CTV gamma 3%/3 mm (%) | - | 94.72 ± 3.56 | 95.59 ± 3.06 |

Table 2. Dose agreement of the BeamDoseNet prediction and final generated plans with the clinical MC reference.

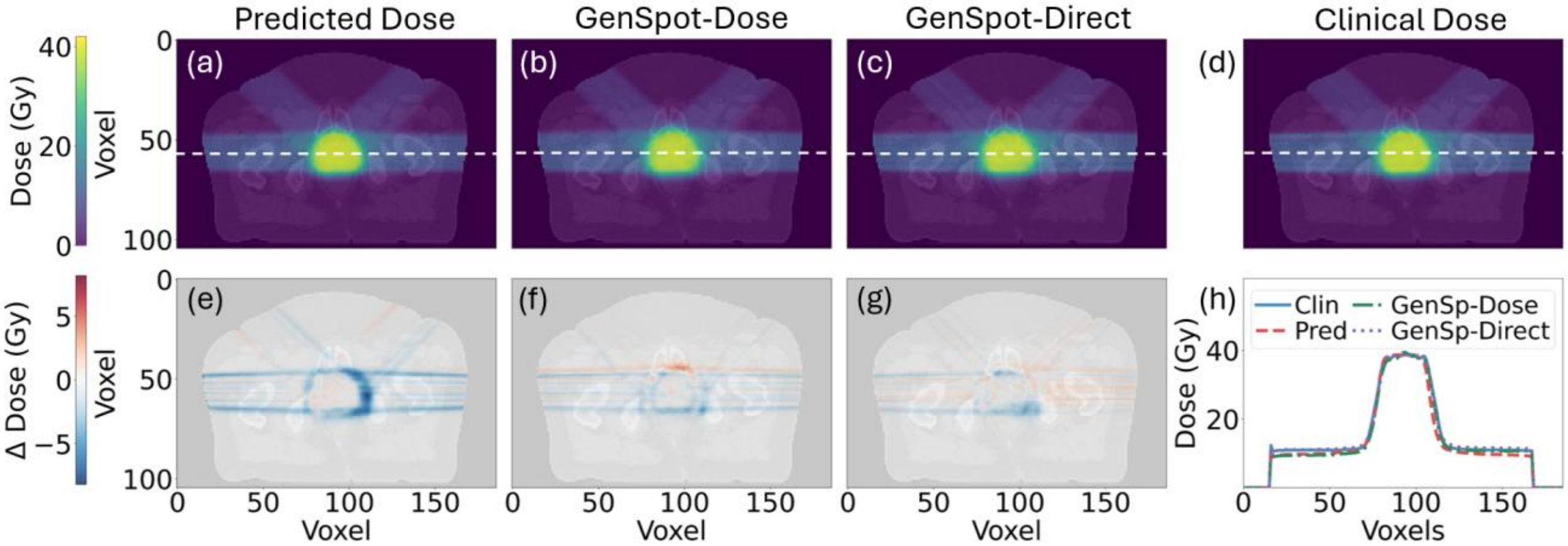

Figure 3. Representative composite doses: (a) BeamDoseNet prediction, (b) GenSpot-Dose MC, (c) GenSpot-Direct MC, and (d) clinical MC reference. Panels (e)-(g) show signed differences between (a)-(c) and (d), calculated as evaluated minus reference dose. Panel (h) shows profiles along the dashed line in (a)-(d).

## 3.3 Target coverage and OAR dose

Both workflows produced CTV dose-volume endpoints close to the clinical reference (Table 3), with no statistically significant differences in $D_{95\%}$ or $D_{5\%}$ (all $p \geq 0.214$). Mean $D_{95\%}$ differences were +0.02 ± 0.26 Gy for GenSpot-Direct and +0.06 ± 0.24 Gy for GenSpot-Dose; corresponding $D_{5\%}$ differences were +0.04 ± 0.31 and −0.01 ± 0.32 Gy.

Both workflows yielded lower mean rectal $D_{5\%}$ than the clinical reference, with paired differences of −1.53 Gy for GenSpot-Direct ($p = 0.077$) and −2.45 Gy for GenSpot-Dose ($p = 0.040$). GenSpot-Direct also had lower bladder $D_{mean}$ and $D_{5\%}$, with mean differences of −0.34 and −1.97 Gy, respectively; the $D_{5\%}$ reduction was statistically significant ($p = 0.001$). GenSpot-Dose had higher bladder $D_{mean}$ (+0.56 Gy; $p = 0.023$), whereas its bladder $D_{5\%}$ differed by only +0.13 Gy ($p = 0.826$). Mean femoral-head $D_{mean}$ was higher by 0.33 Gy for GenSpot-Direct ($p < 0.001$) and 0.27 Gy for GenSpot-Dose ($p = 0.004$).

| Endpoint | Clinical MC | GenSpot-Direct (difference) | GenSpot-Dose (difference) | p(Direct) | p(Dose) |
| --- | --- | --- | --- | --- | --- |
| CTV $D_{95\%}$ | 37.69 ± 1.06 | 37.71 ± 1.01 (+0.02 ± 0.26) | 37.74 ± 1.00 (+0.06 ± 0.24) | 0.698 | 0.214 |

| **Endpoint** | **Clinical MC** | **GenSpot-Direct (difference)** | **GenSpot-Dose (difference)** | **p(Direct)** | **p(Dose)** |
| --- | --- | --- | --- | --- | --- |
| CTV $D_{5\%}$ | 39.20 ± 1.13 | 39.23 ± 1.05 (+0.04 ± 0.31) | 39.19 ± 1.08 (−0.01 ± 0.32) | 0.517 | 0.875 |
| Rectum $D_{mean}$ | 6.30 ± 2.33 | 6.25 ± 2.13 (−0.04 ± 1.17) | 5.62 ± 2.03 (−0.68 ± 1.60) | 0.863 | 0.040 |
| Rectum $D_{5\%}$ | 28.14 ± 6.77 | 26.61 ± 6.04 (−1.53 ± 4.23) | 25.69 ± 6.01 (−2.45 ± 5.77) | 0.077 | 0.040 |
| Bladder $D_{mean}$ | 8.37 ± 4.07 | 8.03 ± 4.46 (−0.34 ± 1.10) | 8.93 ± 4.38 (+0.56 ± 1.18) | 0.128 | 0.023 |
| Bladder $D_{5\%}$ | 34.71 ± 5.32 | 32.75 ± 5.87 (−1.97 ± 2.64) | 34.84 ± 5.02 (+0.13 ± 2.98) | 0.001 | 0.826 |
| Femoral heads $D_{mean}$ | 6.74 ± 1.13 | 7.07 ± 0.87 (+0.33 ± 0.42) | 7.01 ± 1.05 (+0.27 ± 0.43) | <0.001 | 0.004 |
| Femoral heads $D_{5\%}$ | 12.16 ± 1.33 | 12.88 ± 1.13 (+0.72 ± 0.78) | 12.56 ± 1.49 (+0.40 ± 0.66) | <0.001 | 0.005 |

Table 3. Target and OAR dose-volume endpoints for clinical plans and final generated plans (Gy). Values are reported per plan as mean ± standard deviation. p(Direct) and p(Dose) denote p-values from two-sided paired t-tests comparing GenSpot-Direct and GenSpot-Dose, respectively, with the matched clinical plans.

Figure 4 shows closely grouped target and bladder DVHs. The GenSpot-Dose femoral-head DVHs were close to the clinical reference, whereas GenSpot-Direct showed a higher-dose shift and the BeamDoseNet-predicted curves were generally lower.

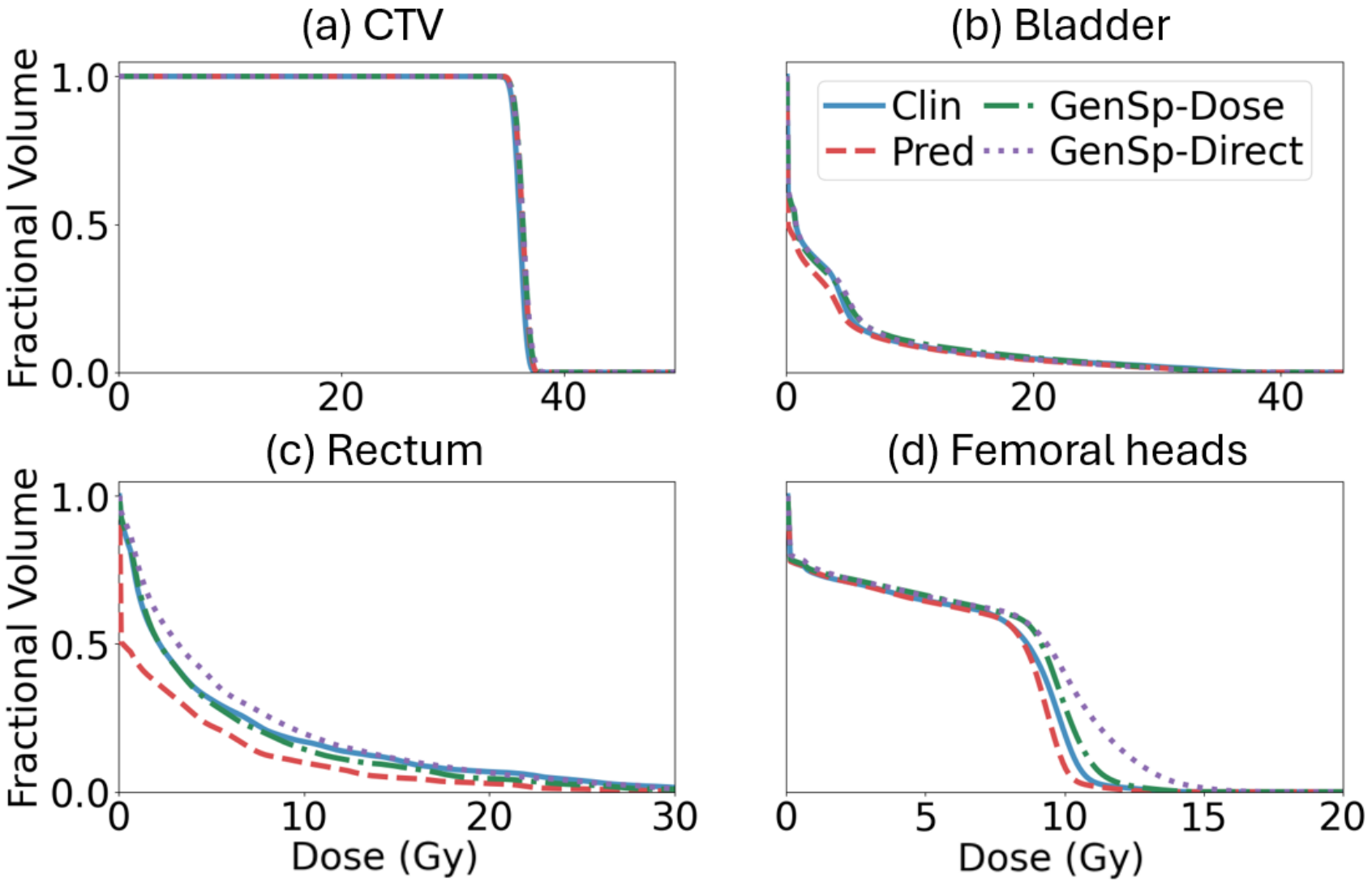

Figure 4. Composite-plan DVHs for (a) CTV, (b) bladder, (c) rectum, and (d) femoral heads. Curves compare the clinical MC reference, BeamDoseNet prediction, and MC doses from GenSpot-Dose and GenSpot-Direct for a representative plan.

### 3.4 Fulfillment of planning criteria

Both workflows met the CTV coverage and hot-volume criteria in all 26 patients, and all plans satisfied every evaluated rectal criterion (Table 4). All 13 criteria were met in 25/26 GenSpot-Direct plans (96.2%), matching the clinical-reference rate, and in 24/26 GenSpot-Dose plans (92.3%).

GenSpot-Direct exceeded the bladder $V_{50\%}$ and right femoral-head $V_{40\%}$ limits in the same patient, whose clinical plan also exceeded the bladder $V_{50\%}$ limit. GenSpot-Dose exceeded the bladder $V_{50\%}$ limit in one patient and the left femoral-head V40% limit in another. Individual patients could fail more than one criterion.

| Criteria group | Clinical MC | GenSpot-Direct | GenSpot-Dose |
| --- | --- | --- | --- |
| CTV (2 checks) | 26/26 (100.0%) | 26/26 (100.0%) | 26/26 (100.0%) |
| Bladder (2 checks) | 25/26 (96.2%) | 25/26 (96.2%) | 25/26 (96.2%) |
| Rectum (3 checks) | 26/26 (100.0%) | 26/26 (100.0%) | 26/26 (100.0%) |
| Both femoral heads (6 checks) | 26/26 (100.0%) | 25/26 (96.2%) | 25/26 (96.2%) |
| All evaluated criteria | 25/26 (96.2%) | 25/26 (96.2%) | 24/26 (92.3%) |

Table 4. Planning-criterion fulfillment in test patients with complete criterion records.

### 3.5 Robustness under setup and range uncertainty

Across the 21 setup-range scenarios, cohort-mean worst-case CTV $D_{95\%}$ exceeded 95% of prescription for both workflows: 96.18 ± 1.19% for GenSpot-Direct and 96.26 ± 1.03% for GenSpot-Dose, compared with 96.51 ± 1.08% for the clinical reference (Table 5). Although all three cohort means exceeded 95% of prescription, patient-level worst-case CTV $D_{95\%}$ exceeded this threshold in 23/26 GenSpot-Direct plans (88.5%), 24/26 GenSpot-Dose plans (92.3%), and 25/26 clinical reference plans (96.2%).

The generated-plan means were 0.33 and 0.25 percentage points lower, respectively. Mean worst-case CTV $D_{5\%}$ was 39.66 ± 1.01 Gy for GenSpot-Direct and 39.90 ± 1.05 Gy for GenSpot-Dose, close to the clinical value of 39.66 ± 1.03 Gy.

Mean worst-case rectal $D_{5\%}$ was lower for both workflows: 29.60 ± 3.21 Gy for GenSpot-Direct and 29.53 ± 3.50 Gy for GenSpot-Dose, versus 30.96 ± 3.87 Gy for the clinical reference. Worst-case bladder $D_{5\%}$ was 35.45 ± 3.76, 37.11 ± 3.05, and 37.05 ± 2.81 Gy, respectively. Mean worst-case femoral-head $D_{mean}$ was 7.87 Gy for GenSpot-Direct and 7.94 Gy for GenSpot-Dose, compared with 7.62 Gy for the clinical plans.

| Structure | Metric | Clinical MC | GenSpot-Direct | GenSpot-Dose |
| --- | --- | --- | --- | --- |
| CTV | $D_{95\%}$ (% Rx) | 96.51 ± 1.08 | 96.18 ± 1.19 | 96.26 ± 1.03 |
| | $D_{5\%}$ (Gy) | 39.66 ± 1.03 | 39.66 ± 1.01 | 39.90 ± 1.05 |
| Rectum | $D_{mean}$ (Gy) | 8.39 ± 2.64 | 8.19 ± 2.26 | 7.72 ± 2.27 |
| | $D_{5\%}$ (Gy) | 30.96 ± 3.87 | 29.60 ± 3.21 | 29.53 ± 3.50 |
| Bladder | $D_{mean}$ (Gy) | 9.54 ± 4.23 | 9.11 ± 4.62 | 10.13 ± 4.54 |
| | $D_{5\%}$ (Gy) | 37.05 ± 2.81 | 35.45 ± 3.76 | 37.11 ± 3.05 |
| Femoral heads, combined | $D_{mean}$ (Gy) | 7.62 ± 1.16 | 7.87 ± 1.10 | 7.94 ± 1.09 |
| | $D_{5\%}$ (Gy) | 13.64 ± 1.39 | 14.06 ± 1.53 | 14.12 ± 1.55 |

Table 5. Worst-case dose-volume endpoints in 26 test patients across 21 setup-range scenarios.

### 3.6 Eclipse integration and estimated beam-on time

All 10 generated plans in the five-patient substudy were successfully imported into Eclipse and passed the post-import plan-check script. No spots were flagged outside the expected field size or above 0.75 MU. Visual review of the Eclipse DVHs showed target and OAR dose patterns consistent with the MC comparison.

The Eclipse-integrated script yielded mean four-field beam-on-time estimates of 3.64 ± 0.50 min for GenSpot-Direct and 3.55 ± 0.57 min for GenSpot-Dose, compared with 3.48 ± 0.73 min for the clinical plans. Mean patient-paired differences were +0.16 ± 0.25 and +0.07 ± 0.18 min, corresponding to mean increases of 9.7 and 4.1 s (Table 1).

## 4. Discussion

This study demonstrates rapid, automated proton planning through deep learning and prescription-guided refinement. Given anatomy, prescription, and predefined beam geometry, both workflows produced plans with final target dosimetry close to clinical references. Across 26 test patients, both workflows met the evaluated nominal CTV coverage and hot-volume criteria. All 13 planning criteria were satisfied in 96.2% of GenSpot-Direct plans and 92.3% of GenSpot-Dose plans, compared with 96.2% of clinical plans. Mean planning times through final refined spot-map generation were 1.73 and 6.11 min, respectively. These findings support learned spot-map generation as a practical route to explicit treatment parameters without patient-specific manual objective tuning or spot editing.

The principal advance beyond the original GenSpot study is the transition from reconstructing an existing dose solution to generating a new plan. The previous framework required a supplied clinical dose that was already known to be achievable. Here, the planning solution was generated from anatomy and prescription information, either directly or through a predicted dose, and then adjusted using the generated plan’s own MC calculation. The PrPSM representation and sparse reconstruction connect learned predictions to explicit spot parameters, while the shared refinement stage addresses residual target-dose deviations. An approximate dose-influence matrix supports bounded spot-weight adjustments while limiting changes to surrounding dose and field contributions. This approach combines learned plan generation with a compact, automated optimization stage rather than requiring repeated manual adjustment of planning objectives.

GenSpot-Direct provides a particularly streamlined route from anatomy to treatment parameters. Its physical CTV MAE of 0.452 Gy was close to the 0.449 Gy obtained with GenSpot-Dose, while both achieved approximately 98% CTV-restricted gamma agreement at 3%/3 mm. Neither workflow showed statistically significant differences from the clinical reference in CTV $D_{95\%}$ or $D_{5\%}$ (all $p > 0.05$), consistent with the small observed mean differences. Thus, an intermediate predicted dose was not necessary to obtain the observed target-dose performance. GenSpot-Dose nevertheless offers a complementary approach, retaining an explicit dosimetric input and yielding slightly lower mean physical and biological CTV errors and higher biological-dose gamma agreement. Mean rectal doses were lower with GenSpot-Dose, whereas mean bladder doses were lower with GenSpot-Direct. Both workflows produced statistically significant increases in femoral-head $D_{mean}$ relative to the clinical reference, although the mean increases were small in absolute magnitude: 0.33 Gy for GenSpot-Direct and 0.27 Gy for GenSpot-Dose (both $p \leq 0.005$). These endpoint-dependent trade-offs support the workflows as complementary approaches rather than indicating consistent superiority of either pathway.

Comparison with BeamDoseNet clarifies the distinction between predicting a dose and generating a plan. The prediction had a lower physical CTV MAE than the final GenSpot-Dose plan, but the final plan had lower body MAE and higher CTV gamma agreement. Target dose-volume endpoints remained close to the clinical reference, while the rectal sparing predicted by BeamDoseNet was only partly retained after spot reconstruction and refinement. This pattern shows that the generation process did not simply reproduce every feature of its dose input. Sparse reconstruction restricts the solution to combinations of commissioned energies and spot weights, and refinement adjusts those parameters toward prescription-based objectives. A matched stage-wise comparison would help separate the contributions of dose prediction, reconstruction, and refinement to the final dose distribution.

Computational efficiency reflects the entire generation pipeline rather than neural-network inference alone. Mean planning times from DICOM loading through final refined spot-map generation were 1.73 min for GenSpot-Direct and 6.11 min for GenSpot-Dose, excluding the final MC dose calculation, which required an additional 52 s for each workflow. Most of the difference in initial-generation time arose from preprocessing and mask generation; inference and sparse reconstruction were comparatively short. The timing advantage of GenSpot-Direct therefore reflects both its streamlined pathway and the current preprocessing implementation. This identifies an opportunity to accelerate GenSpot-Dose through implementation improvements while retaining its explicit dose-guided interface.

Robustness assessment across 21 setup–range scenarios demonstrated that close nominal agreement did not eliminate differences under uncertainty. The lower observed patient-level pass rates, despite acceptable cohort-average coverage, reveal limitations that would be obscured by reporting mean worst-case endpoints alone. A possible contributor is the current refinement strategy, which corrects nominal target-dose deviations without explicitly penalizing undercoverage across uncertainty scenarios. Incorporating scenario-based coverage objectives into refinement could help address this limitation, but the effects on OAR sparing and computational efficiency would need to be evaluated. Examining the spatial patterns of undercoverage and the scenarios responsible for criterion failure could also help identify where additional refinement is needed. These findings support patient-specific robustness assessment as an essential acceptance step, with plans that fail the coverage criterion requiring further adjustment rather than acceptance based on nominal dosimetry or cohort-average performance.

Explicit spot-map generation also enabled practical integration with the clinical treatment planning system (TPS). Both workflows used fewer active spots on average than the clinical plans, with a statistically significant reduction for GenSpot-Dose ($p = 0.007$). Mean active energy-layer counts were slightly higher for GenSpot-Direct ($p = 0.036$) and lower for GenSpot-Dose ($p = 0.020$), with absolute differences of approximately 3.5 layers per four-field plan. Total proton numbers did not differ significantly from the clinical references. All 10 generated plans in the five-patient Eclipse substudy were imported successfully and passed the post-import checks, and visual DVH comparisons were consistent with the MC findings. Mean estimated beam-on times were only 9.7 s longer for GenSpot-Direct and 4.1 s longer for GenSpot-Dose than for the matched clinical plans. Together, these results demonstrate technical TPS integration in the evaluated subset and show that rapid automated generation was accompanied by similar spot-map characteristics and estimated beam-on times.

The two pathways provide several opportunities for personalized planning. GenSpot-Dose could use modified dose inputs to express desired target-dose shaping or OAR trade-offs, whereas GenSpot-Direct could incorporate richer spatial prescription or preference maps. The common refinement stage offers another means of control through patient-specific objectives, OAR penalties, and uncertainty-aware terms. These directions would allow future studies to examine how requested planning preferences translate into final calculated dose. The intended clinical role is to provide plans for institutional evaluation and approval, or starting points for targeted adjustment when individual clinical goals require it.

The main limitations are the single-institution prostate SBRT cohort, standardized four-field arrangement, and 26-patient test set. External validation across treatment sites and beam configurations will establish broader applicability, while matched stage-wise comparisons would quantify the contributions of reconstruction and refinement. Automation begins with supplied contours, prescription, and beam geometry, so computational planning time does not represent the entire clinical workflow. The Eclipse substudy establishes import feasibility and script-based compatibility rather than measured delivery. Structured multidisciplinary review, phantom delivery, patient-specific QA, and assessment of total workflow and hands-on time are the next steps toward clinical translation.

## 5. Conclusion

GenSpot-Direct and GenSpot-Dose generated proton plans from contoured CT, prescription information, and predefined beam geometry using learned spot-map generation and a single prescription-guided refinement pass. In 26 test patients, both workflows achieved target dosimetry close to clinical references and met all evaluated nominal target criteria. Mean times to final spot-map generation were 1.73 and 6.11 min, respectively, excluding final MC dose recalculation. The worst-case target-coverage criterion was met in 23/26 GenSpot-Direct plans and 24/26 GenSpot-Dose plans, compared with 25/26 clinical references. Successful Eclipse import and script-based checks in five patients demonstrated technical integration feasibility. These findings support rapid automated proton plan generation, while patient-specific robustness assessment, clinical review, and delivery validation remain necessary before clinical use.